\documentclass[conference,10pt,letterpaper]{IEEEtran}
\usepackage[T1]{fontenc}
\usepackage{amsmath,amssymb,cite}
\usepackage{tikz}
\usetikzlibrary{arrows.meta}
\usepackage{balance,needspace}
\newcommand{\revision}[1]{#1}
\usepackage[hidelinks]{hyperref}
\hypersetup{pdftitle={Binary-Output Gelfand--Pinsker Channels: Extreme Strategies and Induced Degradation},pdfauthor={Eitan Spivak and Haim H. Permuter}}
\newtheorem{theorem}{Theorem}
\newtheorem{corollary}{Corollary}

\newcommand{\fmin}{f_{\min}}
\newcommand{\fmax}{f_{\max}}
\newcommand{\fbin}{f_{\mathrm{bin}}}
\newcommand{\CGP}{C_{\mathrm{GP}}}
\newcommand{\cS}{\mathcal S}
\newcommand{\cX}{\mathcal X}
\newcommand{\cV}{\mathcal V}
\newcommand{\cY}{\mathcal Y}
\title{Binary-Output Gelfand--Pinsker Channels:\protect\\
Extreme Strategies and Induced Degradation}
\author{\IEEEauthorblockN{Eitan Spivak}
\IEEEauthorblockA{Ben-Gurion University\\
eitansp@post.bgu.ac.il}
\and
\IEEEauthorblockN{Haim H. Permuter}
\IEEEauthorblockA{Ben-Gurion University\\
haimp@bgu.ac.il}}

\begin{document}
\let\small\normalsize
\let\footnotesize\normalsize
\maketitle
\thispagestyle{empty}
\enlargethispage{2pt}

\begin{abstract}
For a finite-alphabet Gelfand--Pinsker channel with binary output and
no input-cost constraint, we prove that two fixed encoding strategies
suffice and capacity is attained by an auxiliary with at most two values.
One strategy minimizes the probability of output one at each state,
and the other maximizes it. Every finite auxiliary and deterministic
encoder can be replaced by a distribution over these two strategies
without decreasing the Gelfand--Pinsker objective. The proof splits
each auxiliary letter between the extreme strategies while preserving
its conditional state distribution and output law, then merges letters
using the same strategy by conditional data processing. The reduction
fixes the encoder and leaves one strategy-selection probability per
state to optimize.
We also prove that every capacity-achieving binary scheme satisfies
$P_{S\mid V}=P_{Y\mid V}D$ for a stochastic kernel $D$, providing
the degradation condition required by a capacity-achieving nested
polar construction.
\end{abstract}

\begin{IEEEkeywords}
Gelfand--Pinsker channel, auxiliary cardinality, binary output,
noncausal state information, stochastic degradation, polar codes.
\end{IEEEkeywords}

\section{Introduction}
Gelfand and Pinsker~\cite{gp} and Heegard and El Gamal~\cite{heegard}
characterized communication over a memoryless channel with state known
noncausally at the encoder but unavailable at the decoder. For a state
law $P_S$ and channel $W(y\mid x,s)$, the capacity is
\begin{equation}
 \CGP=\max_{P_{V\mid S},\,f}\bigl[I(V;Y)-I(V;S)\bigr].
 \label{eq:gp}
\end{equation}
Here $S$, $X$, and $Y$ denote the state, input, and output; $V$ is an
auxiliary random variable, and $X=f(V,S)$. The joint law is
$P_S(s)P(v\mid s)W(y\mid f(v,s),s)$, and calligraphic letters denote
alphabets. Applications of this framework include coding for memories
with defective cells~\cite{kuznetsov,heegard} and writing on dirty
paper~\cite{costa}. Dirty-paper coding also achieves the capacity
region of the Gaussian multiple-input multiple-output broadcast
channel~\cite{wss}. Other applications include digital watermarking
and information embedding~\cite{moulin,chen}; wet-paper steganography
uses the related defective-memory model~\cite{wetpaper}.

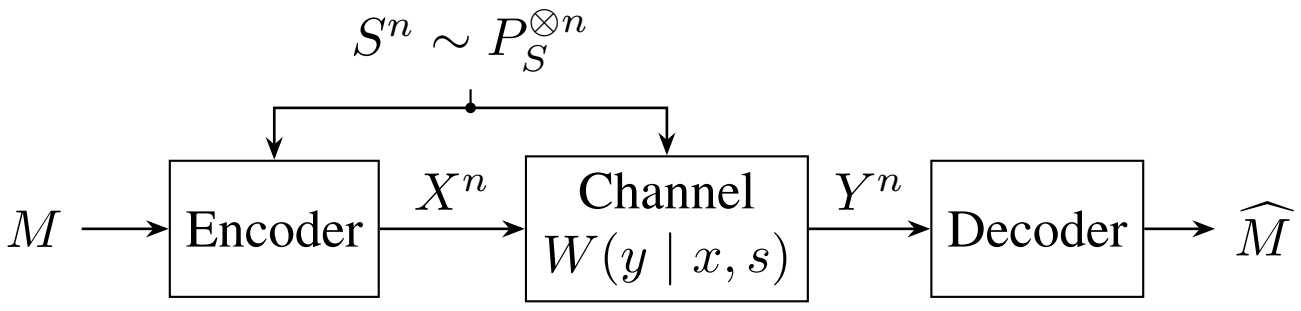
\begin{figure}[!b]
\centering
\begin{tikzpicture}[x=.98cm,y=1cm,
 box/.style={draw,minimum height=9mm,inner sep=3pt,align=center},
 edge/.style={-{Stealth[length=1.5mm]},line width=.5pt}]
\node[box] (enc) at (1.25,0) {Encoder};
\node[box] (chan) at (3.9,0) {Channel\\$W(y\mid x,s)$};
\node[box] (dec) at (6.4,0) {Decoder};
\draw[edge] (-.05,0) node[left] {$M$} -- (enc);
\draw[edge] (enc) -- node[above] {$X^n$} (chan);
\draw[edge] (chan) -- node[above] {$Y^n$} (dec);
\draw[edge] (dec) -- (7.6,0) node[right] {$\widehat M$};
\node (state) at (2.575,1.25) {$S^n\sim P_S^{\otimes n}$};
\draw (state.south) -- (2.575,.8);
\draw[edge] (2.575,.8) -| (enc.north);
\draw[edge] (2.575,.8) -| (chan.north);
\fill (2.575,.8) circle (1pt);
\end{tikzpicture}
\caption{Gelfand--Pinsker model. The message $M$ is independent of the
state sequence. The encoder knows all of $S^n$ before transmission;
the decoder observes only $Y^n$ and estimates $M$.}
\label{fig:gp-model}
\end{figure}

Evaluating~\eqref{eq:gp} requires choosing both $P_{V\mid S}$ and $f$.
For finite binary-output channels without an input-cost constraint,
we show that capacity is attained with $|\cV|\le2$ and give an explicit
construction of a sufficient encoder directly from $W$: at each state,
choose an input minimizing the probability of output one and an input
maximizing it. These choices define two fixed strategies. Only their
selection probabilities $P(T=1\mid S=s)$ remain to be optimized,
one per state, where $T\in\{0,1\}$ labels the strategies.
Thus, the encoder is constructed directly from $W$. The result allows
arbitrary finite input alphabets, and the auxiliary bound is independent
of the number of states.

The original Gelfand--Pinsker paper gives a cardinality bound using
Carath\'eodory's theorem~\cite[Prop.~1(iii)]{gp}. A standard general bound
for a deterministic encoder is~\cite[Sec.~7.6]{egk}
\begin{equation}
 |\cV|\le \min\{|\cX|\,|\cS|,\,|\cY|+|\cS|-1\}.
 \label{eq:general-bound}
\end{equation}
For binary output, its second term is $|\cS|+1$.
Standard methods include the support lemma, based on the
Fenchel--Eggleston--Carath\'eodory theorem~\cite{eggleston,egk},
and perturbation arguments, as used for Marton's broadcast-channel
inner bound~\cite{gohari,agn}. These methods reduce auxiliary support
but do not by themselves identify the encoding strategies.

Strategies are maps from states to inputs, as in Shannon's treatment
of causal encoder side information~\cite{shannon}. For noncausal state
information, Dupuis, Yu, and Willems~\cite{dyw} optimize over conditional
distributions on all $|\cX|^{|\cS|}$ deterministic strategies.
Our reduction retains only the two statewise extremes: every finite
candidate can be split between these strategies and then merged
without decreasing the objective. Nested polar constructions for channels with encoder state information
were studied by Korada and Urbanke~\cite[Sec.~VI-B]{korada} and
En Gad \emph{et al.}~\cite{polar}. The latter achieves GP capacity
when an optimal binary auxiliary induces stochastic degradation
$P_{S\mid V}=P_{Y\mid V}D$~\cite[Property~10, Thm.~15]{polar}.
We establish this condition for every finite, unconstrained,
binary-output GP channel.

\medskip\noindent\textit{Main contribution.}
For finite, unconstrained, binary-output GP channels,
Theorem~\ref{thm:main} reduces every finite candidate to two fixed
statewise extreme strategies without decreasing the objective.
Corollary~\ref{cor:capacity} gives capacity attainment with
$|\cV|\le2$. Theorem~\ref{thm:degradation} further shows that every
capacity-achieving binary scheme induces
$P_{S\mid V}=P_{Y\mid V}D$, supplying the degradation condition
used to obtain nesting in polar GP coding.

\section{Model and Notation}\label{sec:model}
Let $\cS$ and $\cX$ be nonempty finite alphabets, and let
$\cY=\{0,1\}$. The state sequence is independent and identically
distributed with law $P_S$. The channel is memoryless with transition
probabilities $W(y\mid x,s)$. The encoder knows the entire state sequence
before transmission; the decoder observes only the channel output.
Figure~\ref{fig:gp-model} shows the communication model.
There is no input-cost constraint. All logarithms are to base two.
Conditional distributions are used only on events of positive
probability, and zero-mass terms in entropy sums are taken to be zero.

A finite candidate consists of a finite auxiliary alphabet $\cV$,
a conditional distribution $P_{V\mid S}$, and a deterministic encoder
$f:\cV\times\cS\to\cX$.
In~\eqref{eq:gp}, the auxiliary alphabet may be fixed with cardinality
bounded as in~\eqref{eq:general-bound}. Our reduction applies to every
finite candidate, regardless of its auxiliary cardinality.

\section{Extreme-Strategy Reduction}
Fix maps $\fmin,\fmax:\cS\to\cX$ satisfying
\begin{align}
 \fmin(s)&\in\arg\min_{x\in\cX}W(1\mid x,s),\label{eq:min}\\
 \fmax(s)&\in\arg\max_{x\in\cX}W(1\mid x,s).\label{eq:max}
\end{align}
Ties may be resolved arbitrarily. Define the fixed encoder
\begin{equation}
 \fbin(t,s)=
 \begin{cases}
   \fmin(s),&t=1,\\
   \fmax(s),&t=0.
 \end{cases}
 \label{eq:ext-encoder}
\end{equation}
The labels are chosen so that $T=1$ denotes the minimizing strategy.

\begin{theorem}[Two extreme strategies suffice]\label{thm:main}
Suppose $\cY=\{0,1\}$. Let $\cV$ be any finite auxiliary alphabet,
$P_{V\mid S}$ any conditional distribution, and
$f:\cV\times\cS\to\cX$ any deterministic encoder. These choices
induce the joint law
\begin{equation}
 P_{S,V,Y}(s,v,y)=P_S(s)P(v\mid s)W(y\mid f(v,s),s).
 \label{eq:original}
\end{equation}
There exists a conditional distribution $P_{T\mid S}$ on
$T\in\{0,1\}$ such that, using the fixed encoder~\eqref{eq:ext-encoder},
the new joint law is
\begin{equation}
 P_{S,T,Y'}(s,t,y)=P_S(s)P(t\mid s)W(y\mid\fbin(t,s),s),
 \label{eq:binary-law}
\end{equation}
and its Gelfand--Pinsker objective satisfies
\begin{equation}
 I(T;Y')-I(T;S)\ge I(V;Y)-I(V;S).
 \label{eq:domination}
\end{equation}
\end{theorem}

\noindent\textit{Proof idea.}
A binary distribution is determined by a single probability. For each
auxiliary letter $v$, we can therefore preserve its output distribution
by preserving $P(Y=1\mid v)$. The minimizing and maximizing strategies
bracket this probability when averaged over the same conditional state
distribution $P(s\mid v)$. Hence, for a suitable $t_v\in[0,1]$,
\[
\begin{aligned}
P(Y=1\mid v)
={}&t_v\sum_s P(s\mid v)W(1\mid\fmin(s),s)\\
&+(1-t_v)\sum_s P(s\mid v)W(1\mid\fmax(s),s).
\end{aligned}
\]
Thus, we can replace each strategy by a random choice between two
fixed extremes.

Let $T$ record this choice and $Y'$ denote the resulting output.
The choice depends only on $v$, so recording it reveals no further
information about the state once $v$ is known. It can, however, reveal
more about the output. Since the construction preserves the joint
distribution of the original label and the output, replacing $V$ by
$(V,T)$ cannot decrease the objective.

\begin{figure}[t]
\centering
\begin{tikzpicture}[x=1cm,y=0.55cm,
  every node/.style={font=\normalsize},
  letter/.style={draw,rectangle,inner sep=3pt,minimum width=10mm},
  edge/.style={-{Stealth[length=1.5mm]},line width=0.45pt}]
\node at (0,4.2) {Original};
\node at (3,4.2) {Split};
\node at (6.2,4.2) {Merged};
\node[letter] (v1) at (0,2) {$v_1$};
\node at (0,0) {$\vdots$};
\node[letter] (vm) at (0,-2) {$v_m$};
\node[letter] (a1) at (3,3) {$(v_1,1)$};
\node[letter] (b1) at (3,1) {$(v_1,0)$};
\node at (3,0) {$\vdots$};
\node[letter] (am) at (3,-1) {$(v_m,1)$};
\node[letter] (bm) at (3,-3) {$(v_m,0)$};
\node[letter] (one) at (6.2,2) {$T=1$};
\node[letter] (zero) at (6.2,-2) {$T=0$};
\draw[edge] (v1) -- node[above,sloped] {$t_{v_1}$} (a1);
\draw[edge,dashed] (v1) -- node[below,sloped] {$1-t_{v_1}$} (b1);
\draw[edge] (vm) -- node[above,sloped] {$t_{v_m}$} (am);
\draw[edge,dashed] (vm) -- node[below,sloped] {$1-t_{v_m}$} (bm);
\draw[edge] (a1) -- (one);
\draw[edge] (am) -- (one);
\draw[edge,dashed] (b1) -- (zero);
\draw[edge,dashed] (bm) -- (zero);
\end{tikzpicture}
\caption{Auxiliary reduction, with $m$ original letters. Each letter
splits between the minimizing ($T=1$, solid) and maximizing ($T=0$,
dashed) strategies. Descendants using the same strategy are then merged.}
\label{fig:reduction}
\end{figure}
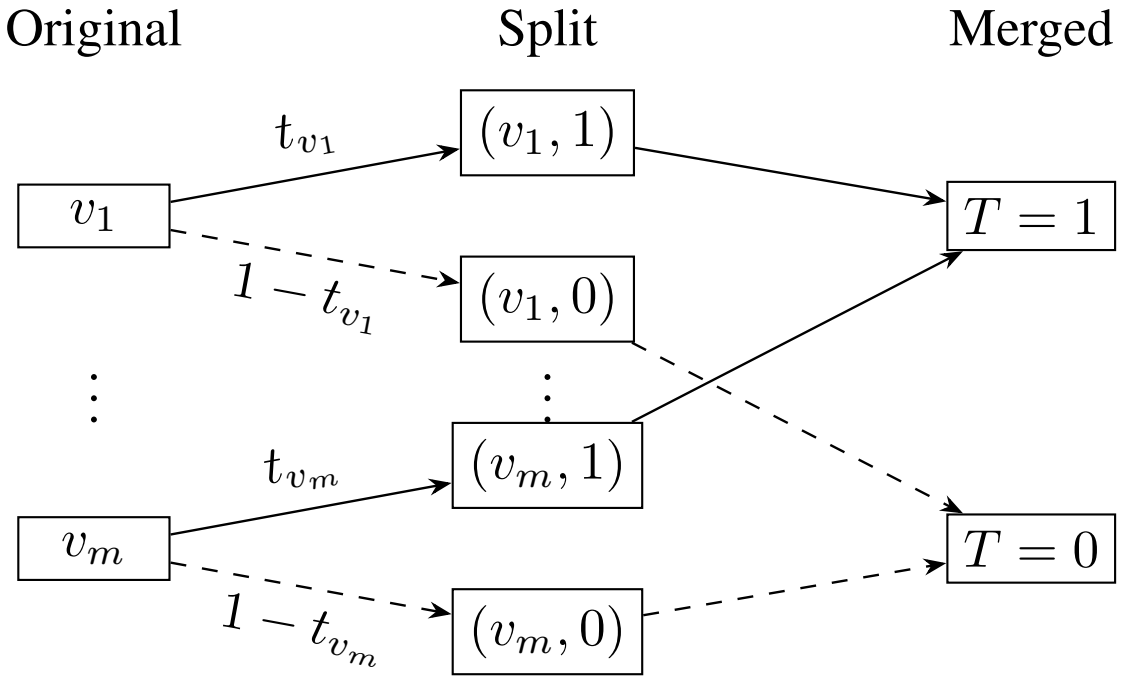

There are now only two encoding strategies, but potentially many
auxiliary labels. Can we discard the old label $V$? Given $S$ and $T$,
the input is already determined. Consequently,
\[
 I(V;Y'\mid T)\le I(V;S\mid T).
\]
Erasing $V$ therefore loses no more output information than it removes
state information. The objective again cannot decrease, leaving the
binary auxiliary $T$. Figure~\ref{fig:reduction} illustrates the
construction.

\noindent\textit{Proof of Theorem~\ref{thm:main}.} Fix an arbitrary finite candidate and restrict attention to auxiliary
letters with $P(V=v)>0$.

\medskip\noindent\textit{Step 1 (Bracket each output law).}
For every $v$ and $s$, the definitions of the extreme strategies give
\begin{equation}
 W(1\mid\fmin(s),s)\le W(1\mid f(v,s),s)
 \le W(1\mid\fmax(s),s).
 \label{eq:pointwise}
\end{equation}
For each $v$, the original conditional output probability is
\begin{equation}
 P(Y=1\mid v)=\sum_s P(s\mid v)W(1\mid f(v,s),s).
 \label{eq:original-average}
\end{equation}
Averaging the preceding pointwise inequalities with respect to
$P(s\mid v)$ therefore gives
\begin{equation}
 \begin{aligned}
 &\sum_s P(s\mid v)W(1\mid\fmin(s),s)\\
 &\quad\le P(Y=1\mid v)\\
 &\quad\le\sum_s P(s\mid v)W(1\mid\fmax(s),s).
 \end{aligned}
 \label{eq:interval}
\end{equation}
By~\eqref{eq:interval}, there exists $t_v\in[0,1]$ such that
\begin{equation}
 \begin{split}
 P(Y=1\mid v)
 ={}&t_v\sum_s P(s\mid v)W(1\mid\fmin(s),s)\\
 &+(1-t_v)\sum_s P(s\mid v)W(1\mid\fmax(s),s).
 \end{split}
 \label{eq:mixture}
\end{equation}

\medskip\noindent\textit{Step 2 (Split auxiliary letters).}
Introduce a binary variable $T$ through
$P(T=1\mid V=v)=t_v$, and define the split joint law by
\begin{equation}
 \begin{split}
 P(s,v,t,y')={}&P_S(s)P(v\mid s)P(t\mid v)\\
 &\mathrel{}\cdot W(y'\mid\fbin(t,s),s).
 \end{split}
 \label{eq:split-law}
\end{equation}
This is a valid candidate with auxiliary $(V,T)$ and deterministic
encoder $(v,t,s)\mapsto\fbin(t,s)$.
The construction preserves the marginal law of $(S,V)$ and gives
$S-V-T$, hence $I(T;S\mid V)=0$.

Under~\eqref{eq:split-law},
\begin{align}
 P(Y'=1\mid v)
 &=\sum_{s,t}P(s\mid v)P(t\mid v)
       W(1\mid\fbin(t,s),s)\nonumber\\
 &=t_v\sum_sP(s\mid v)W(1\mid\fmin(s),s)\nonumber\\
 &\quad +(1-t_v)\sum_sP(s\mid v)W(1\mid\fmax(s),s)\nonumber\\
 &=P(Y=1\mid v),\label{eq:output-preserved}
\end{align}
where the last equality is~\eqref{eq:mixture}. Because both outputs are
binary, this preserves the full conditional output distribution. Thus
$(V,Y')$ and $(V,Y)$ have the same joint distribution, and
$I(V;Y')=I(V;Y)$.

The construction preserves $H(Y')=H(Y)$, the state distribution,
and $H(S\mid V,T)=H(S\mid V)$. Moreover, conditioning reduces entropy:
\begin{equation}
 H(Y'\mid V,T)\le H(Y'\mid V)=H(Y\mid V).
 \label{eq:entropy}
\end{equation}
Therefore,
\begin{equation}
 \begin{aligned}
 &I(V,T;Y')-I(V,T;S)\\
 &\quad=H(Y')-H(Y'\mid V,T)-H(S)+H(S\mid V,T)\\
 &\quad\ge H(Y)-H(Y\mid V)-H(S)+H(S\mid V)\\
 &\quad=I(V;Y)-I(V;S).
 \end{aligned}
 \label{eq:split-inequality}
\end{equation}

\medskip\noindent\textit{Step 3 (Merge by strategy).}
Define the conditional distribution of the binary auxiliary directly by
\begin{equation}
 P(T=t\mid S=s)=\sum_vP(v\mid s)P(t\mid v).
 \label{eq:merge}
\end{equation}
Using this law with encoder $\fbin$ produces exactly the marginal
distribution of $(S,T,Y')$ in~\eqref{eq:split-law}. Therefore the same
notation $Y'$ can be retained after discarding $V$.

Given $S$ and $T$, the transmitted input is $\fbin(T,S)$,
independently of the old auxiliary label $V$. Thus, conditioned on $T$,
the variables form the Markov chain $V-S-Y'$. By conditional data
processing,
\begin{equation}
 I(V;Y'\mid T)\le I(V;S\mid T).
 \label{eq:dpi}
\end{equation}
Using the chain rule, the objective before merging can therefore be
written as
\begin{equation}
 \begin{aligned}
 I(V,T;Y')-I(V,T;S)
 &=I(T;Y')-I(T;S)\\
 &\quad+I(V;Y'\mid T)-I(V;S\mid T)\\
 &\le I(T;Y')-I(T;S).
 \end{aligned}
 \label{eq:merge-inequality}
\end{equation}
Hence, merging by strategy does not decrease the objective.
Combining the splitting and merging inequalities gives
\begin{equation}
 \begin{aligned}
 I(V;Y)-I(V;S)
 &\le I(V,T;Y')-I(V,T;S)\\
 &\le I(T;Y')-I(T;S).
 \end{aligned}
 \label{eq:reduction-chain}
\end{equation}
This proves the claimed reduction.
\hfill$\square$

\Needspace{14\baselineskip}
\noindent\revision{Applying the reduction to a capacity-achieving
candidate gives the following cardinality bound.}

\begin{corollary}[Binary auxiliary achieves capacity]\label{cor:capacity}
The Gelfand--Pinsker capacity is attained by an auxiliary with at most
two active letters, i.e., $|\cV|\le2$, using the fixed encoder $\fbin$.
Labeling this auxiliary by $T\in\{0,1\}$,
\begin{equation}
 \CGP=\max_{P_{T\mid S}}\bigl[I(T;Y')-I(T;S)\bigr],
 \label{eq:binary-capacity}
\end{equation}
where the mutual informations are evaluated under~\eqref{eq:binary-law}.
\end{corollary}
\begin{IEEEproof}
Apply Theorem~\ref{thm:main} to a capacity-achieving finite
candidate~\cite{gp,egk}; the resulting binary candidate cannot have
objective greater than $\CGP$, so it also attains capacity.
\end{IEEEproof}

The bound of two is sharp: a single-state noiseless binary channel
has capacity one bit per use, whereas a constant auxiliary gives zero.

\section{Induced Degradation}
\revision{Corollary~\ref{cor:capacity} provides a capacity-achieving binary
auxiliary. We next establish induced stochastic degradation for
binary-output GP channels, with nested polar coding as one application.}

\begin{theorem}[Degradation of an optimal binary scheme]\label{thm:degradation}
Consider the GP model of Section~\ref{sec:model} with
$\cY=\{0,1\}$. Let $V\in\{0,1\}$, and let $P_{V\mid S}$ and
$f:\{0,1\}\times\cS\to\cX$ be any capacity-achieving pair.
Under the induced joint distribution
\begin{equation}
 P(s,v,y)=P_S(s)P(V=v\mid S=s)W(y\mid f(v,s),s),
 \label{eq:degradation-law}
\end{equation}
we have $I(V;Y)-I(V;S)=\CGP$. Then there exists a stochastic
kernel $D:\cY\to\cS$ such that
\begin{equation}
 P(S=s\mid V=v)=\sum_{y\in\{0,1\}}P(Y=y\mid V=v)D(s\mid y)
 \label{eq:degradation}
\end{equation}
for every $s\in\cS$ and every $v$ with $P(V=v)>0$.
\end{theorem}

\noindent\textit{Proof idea.}
We first solve the degradation equations to obtain an explicit
candidate kernel. Its nonnegativity follows if each state posterior
$P(V=1\mid S=s)$ lies between the two output posteriors
$P(V=1\mid Y=0)$ and $P(V=1\mid Y=1)$. We establish this bound
using optimality, then verify normalization and the degradation
identity.

\noindent\textit{Proof of Theorem~\ref{thm:degradation}.}
First assume that
\begin{equation}
 \begin{gathered}
 P_S(s)>0,\qquad P(Y=y)>0,\\
 P(V=v\mid Y=y)>0
 \end{gathered}
 \label{eq:positive-case}
\end{equation}
for every $s\in\cS$ and $v,y\in\{0,1\}$, and that
$P(V=1\mid Y=0)\ne P(V=1\mid Y=1)$.
The remaining cases are addressed in Step~4.

\medskip\noindent\textit{Step 1 (Construct a candidate kernel).}
Consider the equations
\begin{equation}
 P(S=s\mid V=v)=\sum_{y\in\{0,1\}}P(Y=y\mid V=v)D(s\mid y),
 \label{eq:kernel-equations}
\end{equation}
for $v\in\{0,1\}$. For each fixed $s$, these are two linear
equations in $D(s\mid0)$ and $D(s\mid1)$. Solving them and
applying Bayes' rule gives the candidate kernel
\begin{equation}
 \begin{aligned}
 &D(s\mid y)=\frac{P_S(s)}{P(Y=y)}\\
 &\quad\cdot\frac{P(V=1\mid S=s)-P(V=1\mid Y=1-y)}
 {P(V=1\mid Y=y)-P(V=1\mid Y=1-y)}.
 \end{aligned}
 \label{eq:kernel}
\end{equation}
for $y\in\{0,1\}$, where $1-y$ denotes the other output symbol.
We verify nonnegativity and normalization below.

\medskip\noindent\textit{Step 2 (Nonnegativity).}
Define
\begin{equation}
 g(v,s)=\prod_{y\in\{0,1\}}
       P(V=v\mid Y=y)^{W(y\mid f(v,s),s)}.
 \label{eq:score}
\end{equation}
For the capacity-achieving pair, applying the update in
Dupuis, Yu, and Willems~\cite[Eq.~(3)]{dyw} yields
\begin{equation}
 P(V=v\mid S=s)=\frac{g(v,s)}{g(0,s)+g(1,s)}.
 \label{eq:score-opt}
\end{equation}

Fix $s$. The geometric-mean bounds and the identity
$P(V=0\mid Y=y)=1-P(V=1\mid Y=y)$ give
\begin{equation}
 \begin{aligned}
 \min_yP(V=1\mid Y=y)&\le g(1,s)\\
                     &\le\max_yP(V=1\mid Y=y),\\
 1-\max_yP(V=1\mid Y=y)&\le g(0,s)\\
                     &\le1-\min_yP(V=1\mid Y=y).
 \end{aligned}
 \label{eq:score-bounds}
\end{equation}
Therefore,
\begin{equation}
 \begin{aligned}
 &g(0,s)\min_yP(V=1\mid Y=y)\\
 &\qquad\le[1-\min_yP(V=1\mid Y=y)]g(1,s).
 \end{aligned}
 \label{eq:lower-cross}
\end{equation}
Rearranging and using~\eqref{eq:score-opt} yields
\begin{equation}
 \begin{aligned}
 \min_yP(V=1\mid Y=y)
 &\le\frac{g(1,s)}{g(0,s)+g(1,s)}\\
 &=P(V=1\mid S=s).
 \end{aligned}
 \label{eq:lower-posterior}
\end{equation}
Similarly, $P(V=1\mid S=s)\le\max_yP(V=1\mid Y=y)$.
Hence
\begin{equation}
 \begin{aligned}
 \min_yP(V=1\mid Y=y)&\le P(V=1\mid S=s)\\
                    &\le\max_yP(V=1\mid Y=y).
 \end{aligned}
 \label{eq:posterior-interval}
\end{equation}
The posterior interval makes the ratio in~\eqref{eq:kernel}
nonnegative, so $D(s\mid y)\ge0$.

\medskip\noindent\textit{Step 3 (Normalization).}
By total probability, for either output $y$,
\begin{equation}
 \begin{aligned}
 P(V=1)={}&P(Y=y)P(V=1\mid Y=y)\\
          &+P(Y=1-y)P(V=1\mid Y=1-y).
 \end{aligned}
 \label{eq:posterior-average}
\end{equation}
Using $\sum_sP_S(s)P(V=1\mid S=s)=P(V=1)$, we obtain
\begin{equation}
 \begin{aligned}
 &P(Y=y)\sum_sD(s\mid y)\\
 &\quad=\frac{P(V=1)-P(V=1\mid Y=1-y)}
 {P(V=1\mid Y=y)-P(V=1\mid Y=1-y)}\\
 &\quad=P(Y=y),
 \end{aligned}
 \label{eq:kernel-normalization}
\end{equation}
where the last equality follows from~\eqref{eq:posterior-average}.
Dividing by $P(Y=y)>0$ gives $\sum_sD(s\mid y)=1$.
Thus $D$ is a stochastic kernel. By construction it solves
\eqref{eq:kernel-equations}, proving~\eqref{eq:degradation} in this case.

\Needspace{5\baselineskip}
\medskip\noindent\textit{Step 4 (Remaining cases).}

\smallskip\noindent\textit{(a) Zero-probability states.}
Discard states with $P_S(s)=0$, then reinstate them with
$D(s\mid y)=0$.

\smallskip\noindent\textit{(b) One active auxiliary letter.}
Then $V$ is constant, so $V$ and $S$ are independent.

\smallskip\noindent\textit{(c) One active output symbol.}
Since $I(V;Y)=0$, optimality gives
\[
 0\le\CGP=-I(V;S)\le0.
\]
Hence $I(V;S)=0$.

\smallskip\noindent\textit{(d) Equal output posteriors.}
If both outputs occur and
$P(V=1\mid Y=0)=P(V=1\mid Y=1)$, then
\[
 \begin{aligned}
 P(V=v\mid Y=y)&=P(V=v),\\
 g(v,s)&=P(V=v),\\
 g(0,s)+g(1,s)&=1.
 \end{aligned}
\]
Equation~\eqref{eq:score-opt} gives
$P(V=v\mid S=s)=P(V=v)$.
In cases (b)--(d), $D(s\mid y)=P_S(s)$ satisfies~\eqref{eq:degradation}.

\Needspace{14\baselineskip}
\smallskip\noindent\textit{(e) Zero decoder probabilities.}
Suppose both outputs occur and their posteriors differ. Use $0^0=1$
in~\eqref{eq:score}. At any retained state,
\[
 \begin{gathered}
 P(V=v\mid S=s)>0,\quad W(y\mid f(v,s),s)>0\\
 \Longrightarrow\ P(V=v,Y=y)>0.
 \end{gathered}
\]
Thus $g(0,s)+g(1,s)>0$. The normalized-score
update~\eqref{eq:score-opt} is well-defined on the positive-score
support, with zero scores assigned zero mass. Steps~1--3 then apply,
including endpoints zero and one.\hfill$\square$

\medskip\noindent\textit{Application to polar coding.}
En Gad \emph{et al.}~\cite[Construction~14, Thm.~15]{polar}
give a capacity-achieving polar construction for GP channels admitting
an optimal binary auxiliary with $P_{S\mid V}$ stochastically degraded
with respect to $P_{Y\mid V}$. Corollary~\ref{cor:capacity} and
Theorem~\ref{thm:degradation} provide such an auxiliary and degradation
for the finite, unconstrained, binary-output model. Their construction
therefore attains $\CGP$ for this class, with encoding and decoding
complexity $O(n\log n)$.

\section{Conclusion and Future Work}
Two fixed statewise extreme strategies attain the capacity of every
finite, unconstrained, binary-output GP channel, and every
capacity-achieving binary scheme induces stochastic degradation.

Future work includes identifying sufficient encoding strategies and
sharper auxiliary bounds for larger output alphabets. Another direction
is to study analogous reductions for empirical coordination~\cite{coordination},
while preserving achievable target joint distributions. Splitting
and merging could also be organized into a systematic procedure for
deriving cardinality bounds, complementing convex-support and
perturbation methods~\cite{eggleston,gohari,agn}. Finally, state
processes with memory, such as Markov states, raise the question of
whether comparable strategy reductions and degradation relations
extend beyond the memoryless setting~\cite{tan}.

\section*{Acknowledgment}
This work was supported in part by the Israel Science
Foundation (ISF) under Grants 899/21 and 3211/23, and the Israeli
Innovation Authority.

ChatGPT and Codex assisted with some of the mathematical development
and some of the writing throughout the manuscript.

\end{document}